\documentclass[draft]{agujournal2025}
\usepackage{amsmath,amssymb,graphicx,booktabs,siunitx,xurl,float}
\graphicspath{{figures/}}

\begin{document}
\journalname{Journal of Geophysical Research: Atmospheres}
\title{Influence of Secondary-Electron Nonequilibrium on the High-Altitude Electromagnetic Pulse}

\authors{Jiansheng Yao\affil{1}, Yingkui Zhao\affil{a),1}, Yin Xia\affil{a),1}, Xudeng Hang\affil{1}, XiangTing Yu\affil{1} and Delong Xiao\affil{1}}
\affiliation{a)}{Author to whom correspondence should be addressed: \url{Zhao_yingkui@iapcm.ac.cn}, \url{xiayin0719@163.com}.}
\affiliation{1}{Institute of Applied Physics and Computational Mathematics, Beijing 100084, China}
\authoraddr{Yingkui Zhao, \url{Zhao_yingkui@iapcm.ac.cn}; Yin Xia, \url{xiayin0719@163.com}}

\keypoints
{High-energy secondary electrons are modeled kinetically to assess how their relaxation affects the high-altitude electric-field pulse.}
{For the representative case, secondary-electron relaxation increases the ground electric-field peak by 25.1\%.}
{}

\maketitle

\begin{abstract}
High-altitude nuclear electromagnetic pulses (HEMPs) can expose electrical infrastructure over large areas to intense fields, 
making accurate estimates important for protection planning. Many HEMP models assume that secondary electrons are in equilibrium 
as soon as they are produced. In reality, energetic secondary electrons lose energy through collisions over finite times, delaying  
the increase in air conductivity. Gilbert et al. represented this delay with a semiempirical conductivity correction, but resolving 
secondary-electron relaxation explicitly over propagation distances of hundreds of kilometers remains computationally demanding. 
Here, we include the dynamics of energetic secondary electrons in a large-scale HEMP simulation and represent lower-energy electrons 
with a fluid model. The simulations show that secondary-electron nonequilibrium lowers conductivity near the rising front of the pulse, 
weakens the secondary current that limits field growth, and increases the peak ground electric field from \SI{39.8}{kV.m^{-1}} to \SI{49.8}{kV.m^{-1}} (about 25\%)
in a representative case. These results show that secondary-electron relaxation should be considered when estimating HEMP strength.
\begin{plainlanguagesummary}
High-altitude nuclear explosions can generate electromagnetic pulses that affect electrical systems over wide areas. Gamma rays from the explosion interact with air molecules and produce energetic electrons; their motion in Earth's magnetic field helps generate the pulse. As these electrons collide with air molecules, they create secondary electrons that affect how easily the air carries electric current. We modeled the motion and energy loss of the more energetic secondary electrons, while treating lower-energy electrons collectively, in a simulation spanning hundreds of kilometers. The model shows that delayed energy loss makes the air carry less current as the pulse begins to rise, allowing a stronger electric field to develop. In a representative case, the modeled peak ground field was about 25\% higher than when this delay was ignored. This shows that secondary-electron dynamics can affect estimates of pulse strength.
\end{plainlanguagesummary}
\end{abstract}


\section{Introduction}

A high-altitude electromagnetic pulse (HEMP) is a large-area pulsed electromagnetic field generated by a nuclear explosion. 
Its waveform and duration are commonly divided into the E1, E2, and E3 phases. E1 has the highest amplitude and causes the 
most severe instantaneous damage to electrical facilities; this study focuses on detailed modeling of E1. Prompt gamma rays 
from a high-altitude burst interact with the atmosphere and produce Compton electrons. Their transverse motion in the geomagnetic 
field drives the primary current and radiated electromagnetic fields, while collisional ionization produces many secondary electrons. 
These secondary electrons change air conductivity and conduction current, screening and reshaping the EMP waveform and affecting 
its propagation and the field observed at the ground \cite{Yao2024EMPPIC,Gilbert2013Nonequilibrium}.

Since the nuclear-test ban, research on high-altitude EMP has relied mainly on numerical simulations and ground experiments to develop 
and validate models \cite{Meng2013HEMP,Li2020ModifiedGamma,RousselDupre2017Hydroflash,Zhang2018IEM,Zhang2019SecondOrderIEM,Zhang2020AsymmetricHEMP,
Fu2018SelfConsistent,DongXie2022SelfConsistent,Wang2025HANEReview}. The classical CHAP model represents Compton electrons by their mean velocity, 
assumes that secondary electrons produced by Compton-electron impact ionization are in equilibrium, and uses fluid equations to describe their 
response to high-altitude EMP \cite{LongleyLongmire1972CHAP,LongmireLongley1973ComptonConductivity,Longmire1978NuclearEMP,Pusateri2015Swarm,Pusateri2016OHMSwarm}. 
Earlier experiments reported a pronounced delay in the air-conductivity response relative to equilibrium predictions \cite{Terekhin2004HEMPMethods}. 
Gilbert et al. \citeA{Gilbert2013Nonequilibrium} used a semi-empirical mobility correction fitted to experimental and simulation results; the conductivity 
at the pulse front was about 25\% of its equilibrium value. With this correction, the peak electric field increased by about 50\% and 100\% for 1 and \SI{6}{MeV} gamma 
rays, respectively. These results show that secondary-electron nonequilibrium can substantially change conductivity and pulse amplitude. The correction does not 
explicitly model the nonequilibrium process or resolve its dependence on electron energy, field strength, and atmospheric density \cite{Li2022ConductivitySensitivity}. 
Yao et al. studied secondary-electron relaxation in sparse atmospheres at kilometer scales using local PIC/MCC simulations \cite{Yao2021XrayHEMP}. The computational 
cost has limited the use of this kinetic treatment in HEMP propagation simulations over hundreds of kilometers.

Farmer et al. \cite{FarmerFriedman2015MultipleScattering,Farmer2016Approximations} examined how assumptions used in HEMP simulations affect pulse amplitude and 
identified secondary-electron nonequilibrium as a key factor in simulation accuracy. The introduction of moving-window methods into high-altitude EMP simulations 
has enabled PIC modeling of Compton-electron motion over hundred-kilometer propagation distances \cite{Friedman2016EMPulse,Yao2024EMPPIC}. Because the secondary-electron 
density is about three orders of magnitude greater than the Compton-electron density, tracking all secondary electrons with PIC would be computationally expensive. 
The collision spectrum indicates that only about 2\% of secondary electrons have energies above \SI{100}{eV}, where kinetic effects are pronounced. We therefore model 
this energetic fraction with PIC and represent the remaining low-energy electrons with a fluid model, reducing the computational cost.

We incorporate secondary-electron nonequilibrium into an existing PIC framework for high-altitude EMP propagation and quantify its effects on pulse amplitude, 
conductivity, and secondary current for the specified gamma-ray source. Section 2 describes the numerical model, Section 3 presents a benchmark comparison 
and the modeled effects, and Section 4 discusses the results.

\section{Numerical Model}
The propagation calculation follows the EMPPIC framework: relativistic Compton electrons generate the primary current, low-energy conduction electrons 
provide the fluid response, and all currents couple to the Maxwell fields. We retain this propagation framework and add a number-conserving kinetic--fluid 
model for ionization-born secondary electrons \cite{Birdsall1991PICMCC,Yao2024EMPPIC}.

The simulations use a one-dimensional radial PIC/FDTD model with three velocity components and a moving window. The nominal burst height is
 \(h_b=\SI{200}{km}\), and the ground observer is \(R_g=\SI{451.2}{km}\) from ground zero (GZ), at observer azimuth \(\phi_{\rm obs}=270^\circ\). 
 The source is restricted to the straight burst--observer ray and begins at the ray's intersection with the \(h_s=\SI{60}{km}\) altitude sphere. 
 Altitude-resolved profiles are sampled at 50, 40, 30, and \SI{25}{km}. The magnetic-field input has dip \(I_B=70^\circ\) and magnetic azimuth \(\phi_B=0^\circ\). 
 In the geometry routine, positive dip points downward toward \(\phi_B\), and magnetic azimuth is measured from north toward east. Observer azimuth is measured from
  east toward north, with \(0^\circ\) east and \(90^\circ\) north.

The ray geometry is constructed on a sphere of radius \(R_e=\SI{6371}{km}\). Ground range is a surface arc, so the geocentric angle is \(\psi=R_g/R_e\). 
Let \(\hat{\mathbf u}_{\rm GZ}\), \(\hat{\mathbf e}_{\rm GZ}\), and \(\hat{\mathbf n}_{\rm GZ}\) be the local up, east, and north unit vectors at GZ. The 
observer and burst positions are
\begin{equation}
\begin{aligned}
\psi &= \frac{R_g}{R_e}=4.058^\circ, \\
\mathbf r_o &= (R_e+h_o)\left[\cos\psi\,\hat{\mathbf u}_{\rm GZ}
 + \sin\psi\left(\cos\phi_{\rm obs}\,\hat{\mathbf e}_{\rm GZ}
 + \sin\phi_{\rm obs}\,\hat{\mathbf n}_{\rm GZ}\right)\right],\\
\mathbf r_b &= (R_e+h_b)\hat{\mathbf u}_{\rm GZ},\qquad
\hat{\boldsymbol\ell}=\frac{\mathbf r_o-\mathbf r_b}{|\mathbf r_o-\mathbf r_b|}.
\end{aligned}
\label{eq:raygeometry}
\end{equation}
Here \(h_o=0\) for the ground receiver. Along the ray, \(\mathbf r(s)=\mathbf r_b+s\hat{\boldsymbol\ell}\); the code locates the source start by solving
 \(|\mathbf r(s_s)|=R_e+h_s\). For the matched input geometry, the resulting burst-to-observer slant range is \SI{499.9}{km}, and the burst-to-source-start
  distance is \SI{341.1}{km}. These are derived geometric distances; \(R_g\) remains the surface-arc ground range.

The moving window has radial width $L_w=\SI{25}{m}$ and contains $N_r=300$ radial cells, giving $\Delta r=L_w/N_r=\SI{0.0833}{m}$. In the matched run, 
its center is offset by $-\SI{7.5}{m}$ relative to the pulse center. After the pulse peak, the window follows the pulse at speed $c$, shifting the field 
and particle arrays by an integer number of radial cells. Newly exposed cells are initialized according to the source and boundary prescription.

Primary Compton electrons and tracked hard secondaries are advanced with the relativistic Boris momentum pusher. For charge \(q=-e\), the kinematic 
relations and split momentum update are
\begin{equation}
\begin{aligned}
\gamma &= \sqrt{1+|\mathbf p|^2/(m_e^2c^2)},\qquad \mathbf v=\mathbf p/(\gamma m_e),\\
\mathbf p^- &= \mathbf p^n+q\mathbf E\,\Delta t/2,\quad
\mathbf t=\frac{q\mathbf B\,\Delta t}{2\gamma^-m_e},\quad
\mathbf s=\frac{2\mathbf t}{1+|\mathbf t|^2},\\
\mathbf p' &= \mathbf p^-+\mathbf p^-\times\mathbf t,\quad
\mathbf p^+ = \mathbf p^-+\mathbf p'\times\mathbf s,\quad
\mathbf p^{n+1}=\mathbf p^++q\mathbf E\,\Delta t/2.
\end{aligned}
\label{eq:boris}
\end{equation}
The path length used for the gas step is estimated as \(\ell\simeq (|\mathbf v^n|+|\mathbf v^{n+1}|)\Delta t/2\). Collision and radiative mass stopping 
powers are log--log interpolated from the embedded ESTAR dry-air table. With mass thickness \(\chi=(10^{-3}\rho)(10^2\ell)\ {\rm g\,cm^{-2}}\), 
where \(\rho\) is in \({\rm kg\,m^{-3}}\) and \(\ell\) in metres, the continuous energy losses are \(\Delta K_{\rm col}=S_{\rm col}(K)\chi\) and 
\(\Delta K_{\rm rad}=S_{\rm rad}(K)\chi\), with \(S\) in \({\rm MeV\,cm^2\,g^{-1}}\). ESTAR values are clamped to the tabulated 10-keV--15-MeV energy interval; 
hence below 10 keV the stopping-power endpoint is held until the configured PIC/S1 cutoff is reached.

When elastic scattering is enabled, the code applies a grouped Gaussian multiple-scattering kick using the Highland/PDG approximation. For \(x/X_0=\chi/X_0\),
\begin{equation}
\theta_{\rm rms}=\min\!\left[1.2,\frac{13.6\ {\rm MeV}}{\beta pc}\sqrt{\frac{x}{X_0}}
\max\!\left(0.1,1+0.038\ln\frac{x/X_0}{\beta^2}\right)\right],
\label{eq:highland}
\end{equation}
where two independent Gaussian angular components are applied in a plane transverse to the particle direction. The particle current is deposited on the radial 
Yee mesh with triangular-shaped-cloud (TSC) weights \(W_j(r_p)\); the weights sum to one over the receiving nodes. In schematic form,
\begin{equation}
J_{\perp,j}= -\frac{e}{V_j}\sum_p w_p\,\mathbf v_{\perp,p}W_j(r_p),\qquad
V_j=\frac{\Omega}{3}\left(r_{j,+}^3-r_{j,-}^3\right),
\label{eq:currentdeposit}
\end{equation}
where \(w_p\) is the physical-particle weight of macro-particle \(p\), and \(V_j\) is the clipped spherical-sector Yee-cell volume. Two conservative binomial 
current-filter passes are used in the matched cases before field coupling.

\begin{figure}[H]
\centering
\includegraphics[width=0.98\linewidth]{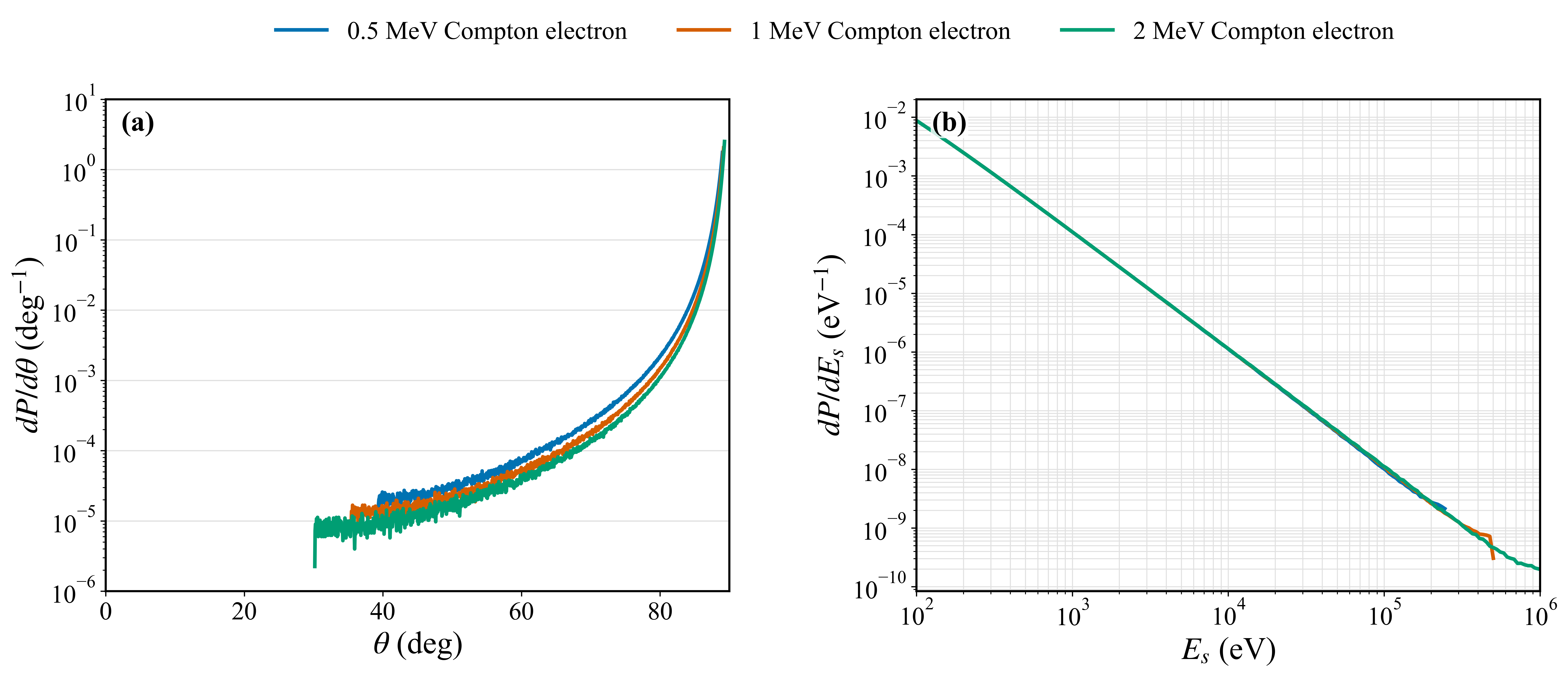}
\caption{M\o ller-sampled secondary-electron birth-angle and kinetic-energy distributions for incident Compton-electron energies of 0.5, 1, 
and \SI{2}{MeV}. Panel (a) shows the polar-angle probability density; panel (b) shows the energy distribution from 0 to \SI{1e6}{eV}, with an 
upper-right inset for energies above \SI{100}{eV}.}
\label{fig:moller}
\end{figure}

The kinetic model for secondary-electron nonequilibrium separates ionization-produced electrons at a kinetic-energy cutoff \(E_c=\SI{100}{eV}\). Above this 
cutoff, secondary electrons are represented by PIC macroparticles. Their birth energies follow the M\o ller electron-impact ionization spectrum, with a \SI{14}{eV} 
effective binding-energy offset and 14.5 target electrons per air molecule in the cross-section normalization. The M\o ller transfer fraction is \(\epsilon=T/K\), 
where \(K\) is the incident-electron kinetic energy and \(T\) is the energy transfer. The implemented differential cross section is
\begin{equation}
\frac{d\sigma}{d\epsilon}
=
\frac{2\pi r_e^2 Z_{\rm air}}{\beta^2(\gamma-1)}
\left[
\frac{(\gamma-1)^2}{\gamma^2}
+\frac{1}{\epsilon}\left(\frac{1}{\epsilon}-\frac{2\gamma-1}{\gamma^2}\right)
+\frac{1}{1-\epsilon}\left(\frac{1}{1-\epsilon}-\frac{2\gamma-1}{\gamma^2}\right)
\right],
\label{eq:moller}
\end{equation}
with \(Z_{\rm air}=14.5\), \(\gamma=1+K/(m_ec^2)\), \(\beta^2=1-\gamma^{-2}\), and \(0<\epsilon\leq1/2\). Here \(T=\epsilon K\) includes the effective 
binding-energy expenditure; the daughter kinetic energy is \(E_{\rm sec}=T-I_{\rm eff}\), with \(T\geq E_c+I_{\rm eff}\). In the incident-electron frame, 
the code samples the secondary polar angle from two-body energy--momentum kinematics:
\begin{equation}
\cos\theta_{\rm sec}=\left[\frac{E_{\rm sec}(K+2m_ec^2)}{K(E_{\rm sec}+2m_ec^2)}\right]^{1/2},\qquad
\phi_{\rm sec}\sim U(0,2\pi),
\label{eq:mollerangle}
\end{equation}
The sampled direction is then rotated into the simulation frame. The energy sampler uses an inverse-\(\epsilon^2\) proposal with rejection according 
to the relativistic M\o ller correction \cite{Geant4PRM}. Figure~\ref{fig:moller} shows the sampled birth-angle and kinetic-energy distributions for 
incident Compton-electron energies of 0.5, 1, and \SI{2}{MeV}. Most secondary electrons lie at low energy and are emitted nearly perpendicular to the 
incident direction. About 2\% exceed \SI{100}{eV}; this energetic group has a forward component relative to the incident Compton-electron direction 
and can contribute in the direction of the Compton current.

For an incident electron of kinetic energy \(K\) traversing a path \(\ell\) through neutral-molecule density \(n_{\rm air}=\rho N_A/M_{\rm air}\), 
the expected number of hard collisions and the corresponding energy-transfer moment are
\begin{equation}
    \bar N_h^{(0)} = n_{\rm air}\ell\,\sigma_h(K),
    \qquad
    \sigma_h(K)=\int_{\epsilon_{\min}}^{1/2}
    \frac{d\sigma}{d\epsilon}\,d\epsilon,
    \qquad
    \Delta E_h^{(0)}=n_{\rm air}\ell\int_{\epsilon_{\min}}^{1/2}
    (\epsilon K)\frac{d\sigma}{d\epsilon}\,d\epsilon,
    \label{eq:moller-moments}
\end{equation}
where \(\epsilon_{\min}=(E_c+I_{\rm eff})/K\), \(E_c=\SI{100}{eV}\), and \(I_{\rm eff}=\SI{14}{eV}\). The hard-collision energy moment is 
limited to the continuous collisional energy loss reported by ESTAR for the same time step. The scaling factor \(s\) limits the hard branch, 
and the remaining loss is assigned to the soft S1 source:
\begin{equation}
    s=\min\!\left(1,\frac{\Delta E_{\rm coll}}{\Delta E_h^{(0)}}\right),
    \qquad
    \bar N_h=s\bar N_h^{(0)},\quad
    \Delta E_h=s\Delta E_h^{(0)},\quad
    \Delta E_s=\max(0,\Delta E_{\rm coll}-\Delta E_h).
    \label{eq:hardsoftsplit}
\end{equation}
The hard-loss moment includes the effective binding-energy expenditure in the primary collisional-loss budget. Within each active cell and time 
step, the code accumulates event-weighted positions, incident energies, and directions to sample daughter states. Macro-particle weights represent 
the corresponding physical electron counts. In the matched run, a quota of one macro-particle per active cell per time step sets the sampling resolution.

For an incident macro-particle representing \(w_p\) physical electrons, the hard branch contributes \(w_p\bar N_h\) PIC secondary-electron pairs, 
while the soft residual contributes \(w_p\Delta E_s/W\) S1 pairs. Here, \(W=\SI{34}{eV}\) is the mean ionization energy. The allocation at each time step is:
\begin{equation}
    N_{\rm PIC,birth}=w_p\bar N_h,
    \qquad
    N_{\rm S1,soft}=w_p\frac{\Delta E_s}{W},
    \qquad
    N_{\rm sec,source}=N_{\rm PIC,birth}+N_{\rm S1,soft}.
    \label{eq:numberconservation}
\end{equation}
The hard and soft terms are disjoint and together give the total secondary-pair source for each time step. The secondary-PIC cascade is disabled; 
energy lost by tracked secondary electrons is returned to the S1 fluid source using \(W\). Table~\ref{tab:number-routing} summarizes the particle-number allocation.

\begin{table}[htbp]
\centering
\caption{Secondary-particle number bookkeeping in the kinetic model that accounts for secondary-electron nonequilibrium. The weights denote physical 
particle counts represented by the numerical source.}
\label{tab:number-routing}
\small
\begin{tabular}{lll}
\toprule
Route & Physical number contribution & Numerical representation \\
\midrule
Hard M\o ller events & \(N_{\rm PIC,birth}=w_p\bar N_h\) & Weighted PIC secondary source \\
Soft residual loss & \(N_{\rm S1,soft}=w_p\Delta E_s/W\) & S1 pair source to Ohm/S1 \\
Total birth source & \(N_{\rm sec,source}=N_{\rm PIC,birth}+N_{\rm S1,soft}\) & Sum deposited once as ion-pair source \\
Cutoff transfer & \(-\Phi_c\) in PIC; \(+\Phi_c\) in Ohm/S1 & Existing macro-weight is moved, not recreated \\
\bottomrule
\end{tabular}
\end{table}

When secondary-electron nonequilibrium is not considered, the collision-produced secondary population is represented by an S1 source and a 
field-dependent Ohm conductivity. In the kinetic model, this closure receives the sub-cutoff transfers, the soft part of primary-electron loss, 
and the unresolved collisional loss of tracked secondary PIC electrons. The fluid electron density follows a local source--reaction balance,
\begin{equation}
    \frac{dn_{e,\mathrm{Ohm}}}{dt}
    = S_{\mathrm{S1}} + (\nu_i-\nu_a)n_{e,\mathrm{Ohm}}
      - \alpha_r n_{e,\mathrm{Ohm}}^2,
    \label{eq:chemistry}
\end{equation}
where \(S_{\mathrm{S1}}\) is the unresolved secondary-electron source in \({\rm m^{-3}s^{-1}}\), \(\nu_i\) and \(\nu_a\) are ionization and attachment 
rates, and \(\alpha_r\) is the recombination coefficient. The source combines the soft-loss conversion using the W value with the flux of transferred PIC 
macro-particle weight. The reaction equation is advanced analytically over each Yee-field substep, with the coefficients held fixed during the substep. 
The reduced field is \(E/N=|\mathbf E_\perp|/N\), with neutral-molecule density \(N=\rho N_A/M_{\rm air}\). The dry-air drift mobility is evaluated 
from the measured Davies--Chantry fit over the 0.6--300 Td range \cite{DaviesChantry1984}. The Ohm branch uses the scalar isotropic transverse 
conductivity \(\sigma_{\rm Ohm}=e n_{e,\rm Ohm}\mu_e\) and current \(\mathbf J_{\rm Ohm}=\sigma_{\rm Ohm}\mathbf E_\perp\). 

The field solver receives the deposited transverse currents from primary Compton electrons, kinetic secondary PIC electrons, and the fluid population. 
These currents source the Maxwell curl equations,
\begin{equation}
\frac{\partial \mathbf B}{\partial t}=-\nabla\times\mathbf E, \qquad
\epsilon_0\frac{\partial \mathbf E}{\partial t}=\frac{1}{\mu_0}\nabla\times\mathbf B-\left(\mathbf J_{\rm p}+\mathbf J_{\rm sec,PIC}+\mathbf J_{\rm Ohm}\right),
\label{eq:maxwell}
\end{equation}
subject to $\nabla\cdot\mathbf B=0$ and $\epsilon_0\nabla\cdot\mathbf E=\rho_q$. The one-dimensional radial Yee/FDTD implementation advances the 
spherical-wave transverse components. For the Ohm response, the electric update includes $\sigma_{\rm Ohm}\mathbf E_\perp$; the primary and kinetic-PIC 
currents are deposited from the particle motion. The plotted Ohm conductivity and current are only the fluid-resolved components; the kinetic-secondary 
current is tracked separately.

The matched propagation cases use \(n=300\), a \SI{25}{m} moving window, field refinement \(1\), two current-filter passes, and electron scattering. 
The long-range ground-waveform calculation advances \(1{,}906{,}368\) time steps. The altitude-profile data are sampled from the matched moving-window 
diagnostics through \SI{25}{km}. The primary and secondary macro-injection rates are 0.25 and 1 macro-particles per cell per time step, respectively; 
the random seed is 7. The equilibrium-assumption fluid case uses the default Ohm/S1 treatment for secondaries. The kinetic model resolves the energetic 
secondary-electron population with PIC using a \SI{100}{eV} cutoff and disables the secondary-PIC cascade. The equilibrium-assumption fluid waveform is 
linearly interpolated onto the kinetic-model observer-time grid for Figure~\ref{fig:ground_kinetic}.

Retarded time at a profile location is defined by
\begin{equation}
    \tau = t_{\rm mid} - \frac{r-r_{\rm source}}{c} - t_{\rm peak},
    \label{eq:retardedtime}
\end{equation}
where \(t_{\rm mid}\) is the profile-sample time, \(r\) is the radial location, \(r_{\rm source}\) is the source reference radius, and \(t_{\rm peak}\) is the QEXP pulse-peak time.

\section{Results}

\subsection{Benchmark comparison}

\begin{figure}[p]
\centering
\includegraphics[width=0.98\linewidth,height=0.72\textheight,keepaspectratio]{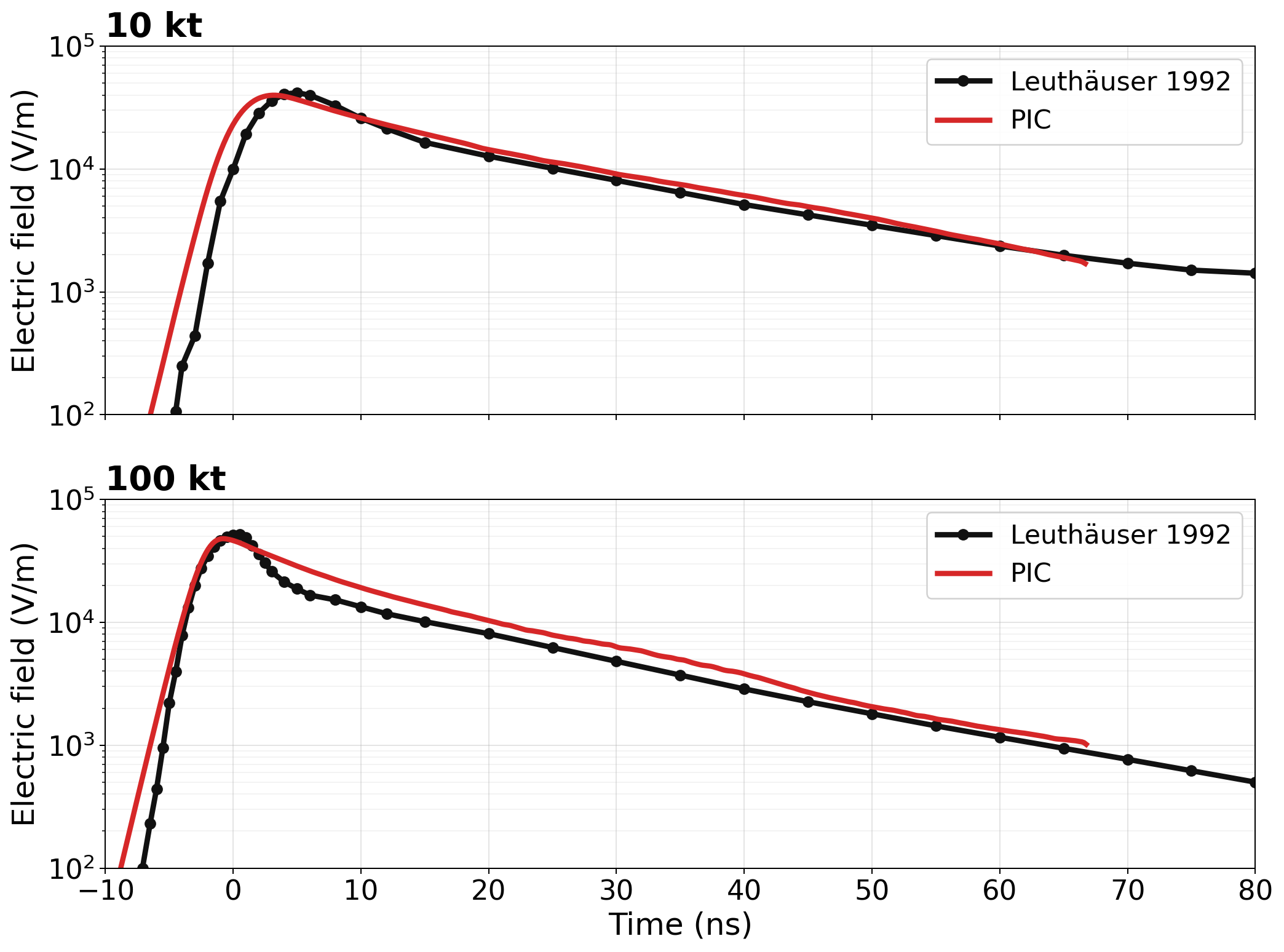}
\caption{Ground electric-field benchmark for the \SI{10}{kt} and \SI{100}{kt} gamma-ray energy-normalization cases. Black symbols show the Leuthäuser (1992) reference values; 
red curves show the present PIC results.}
\label{fig:ground_benchmark}
\end{figure}

Figure~\ref{fig:ground_benchmark} compares the PIC results with Leuthäuser's (1992) reference curves \cite{Leuthaeuser1992TN363} for the 10- and \SI{100}{kt} cases. 
In both cases, the modeled waveforms follow the reference curves through the pulse onset, rapid rise, peak, and subsequent decay.

The two benchmark cases use the same geometry, source time history, and numerical setup; only the gamma-ray energy differs. The simulation settings are summarized 
in Table~\ref{tab:benchmark-parameters}.

\begin{table}[htbp]
\centering
\caption{Key settings for the validation cases shown in Figure~\ref{fig:ground_benchmark}.}
\label{tab:benchmark-parameters}
\small
\begin{tabular}{p{0.34\linewidth}p{0.60\linewidth}}
\toprule
Quantity & Value \\
\midrule
Gamma-ray energy normalization & 10- and \SI{100}{kt} TNT equivalent; monoenergetic \SI{2}{MeV}; gamma-ray ratio 1 \\
QEXP time history & Double-exponential (QEMP); $\alpha=\SI{1}{ns^{-1}}$, $\beta=\SI{0.1}{ns^{-1}}$ \\
Burst height and ray start & \SI{200}{km}; ray starts at the intersection with the \SI{60}{km} altitude sphere, \SI{341.080}{km} from the burst \\
Ground-observer geometry & Sea level; surface arc length \SI{451.2}{km}; azimuth $270^\circ$; slant range \SI{499.886}{km}; incidence angle $21.539^\circ$ \\
Source-region length and ray--field angle & \SI{60}{m}; $89.905^\circ$ \\
Neutral atmosphere & Exponential dry-air density profile \cite{Leuthaeuser1994TN364}; mass density at \SI{60}{km} and sea level is $2.44948\times10^{-4}$ and $1.29536\ {\rm kg\,m^{-3}}$, 
respectively \\
Geomagnetic field & Magnitude \SI{0.47}{G}; dip $67.24^\circ$; magnetic azimuth $0^\circ$ \\
\bottomrule
\end{tabular}
\end{table}

The prompt gamma source is an isotropic point source with a monoenergetic \SI{2}{MeV} spectrum and gamma-ray ratio 1. Its QEXP time history follows the double-exponential (QEMP) form:
\begin{equation}
S_\gamma(\xi)\propto\left[\exp(-\alpha\xi)+\exp(\beta\xi)\right]^{-1},\qquad
\alpha=\SI{1}{ns^{-1}},\quad \beta=\SI{0.1}{ns^{-1}},
\label{eq:benchmark-qexp}
\end{equation}
where \(\xi\) is the unshifted source-time coordinate. The source-time tails are truncated at a probability of \(10^{-8}\) on each side, and the profile is normalized over the 
retained interval, which is shifted to begin at simulation time \(t=0\). The retained interval lasts \SI{200.175}{ns} and contains 0.99999998 of the integrated pulse. The pulse 
reaches its maximum \SI{18.198}{ns} after the interval begins. The gamma-ray energy is normalized to \(4.184\times10^{13}\ {\rm J}\) (10 kt) or \(4.184\times10^{14}\ {\rm J}\) (100 kt), 
corresponding to \(1.30572\times10^{26}\) or \(1.30572\times10^{27}\) emitted \SI{2}{MeV} photons.

\subsection{Effect of secondary-electron nonequilibrium on high-altitude EMP}

\begin{figure}[p]
\centering
\includegraphics[width=0.98\linewidth]{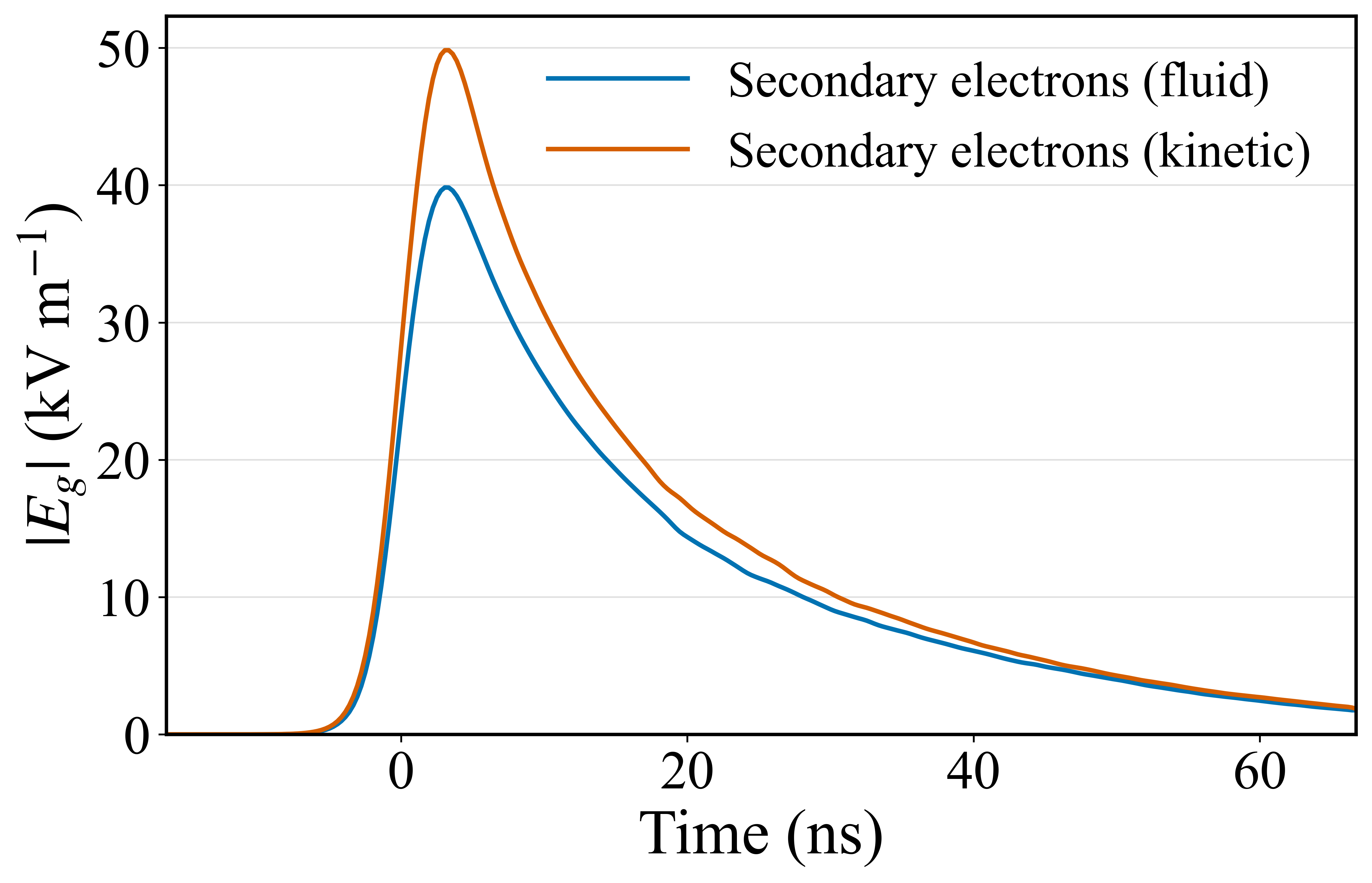}
\caption{Ground electric-field magnitude at a surface range of \SI{451.2}{km} for the \SI{2}{MeV} case with gamma-ray energy normalized to \SI{10}{kt}. Blue and orange curves 
denote the equilibrium-assumption fluid model and the kinetic model accounting for secondary-electron nonequilibrium, respectively; their peak fields are 39.83 and \SI{49.83}{kV.m^{-1}}.}
\label{fig:ground_kinetic}
\end{figure}

Under the same source and observation conditions, we compare the two treatments of secondary-electron response. In Figure~\ref{fig:ground_kinetic}, blue denotes the fluid model 
based on the equilibrium assumption, and orange denotes the kinetic model that accounts for secondary-electron nonequilibrium. At a ground range of \SI{451.2}{km}, the electric-field 
peak is \SI{39.83}{kV.m^{-1}} at \SI{3.06}{ns} for the equilibrium-assumption fluid model and \SI{49.83}{kV.m^{-1}} at \SI{3.34}{ns} for the kinetic model. The largest differences 

\begin{figure}[p]
\centering
\includegraphics[width=0.98\linewidth,height=0.72\textheight,keepaspectratio]{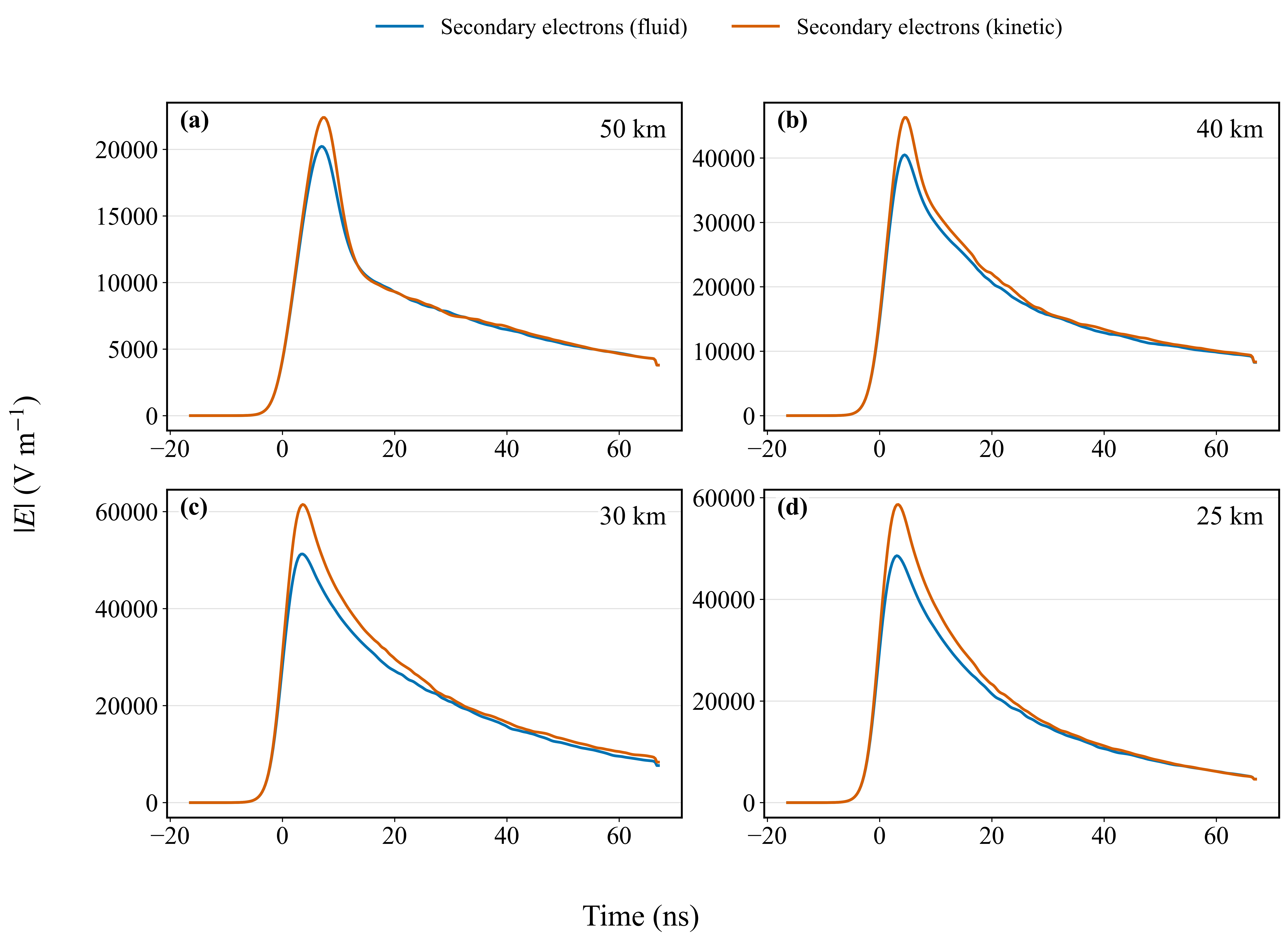}
\caption{Electric-field magnitude profiles at 50, 40, 30, and \SI{25}{km}. Blue denotes the equilibrium-assumption fluid model; orange denotes the kinetic model 
accounting for secondary-electron nonequilibrium.}
\label{fig:efield_profiles}
\end{figure}

\begin{figure}[p]
\centering
\includegraphics[width=0.98\linewidth,height=0.72\textheight,keepaspectratio]{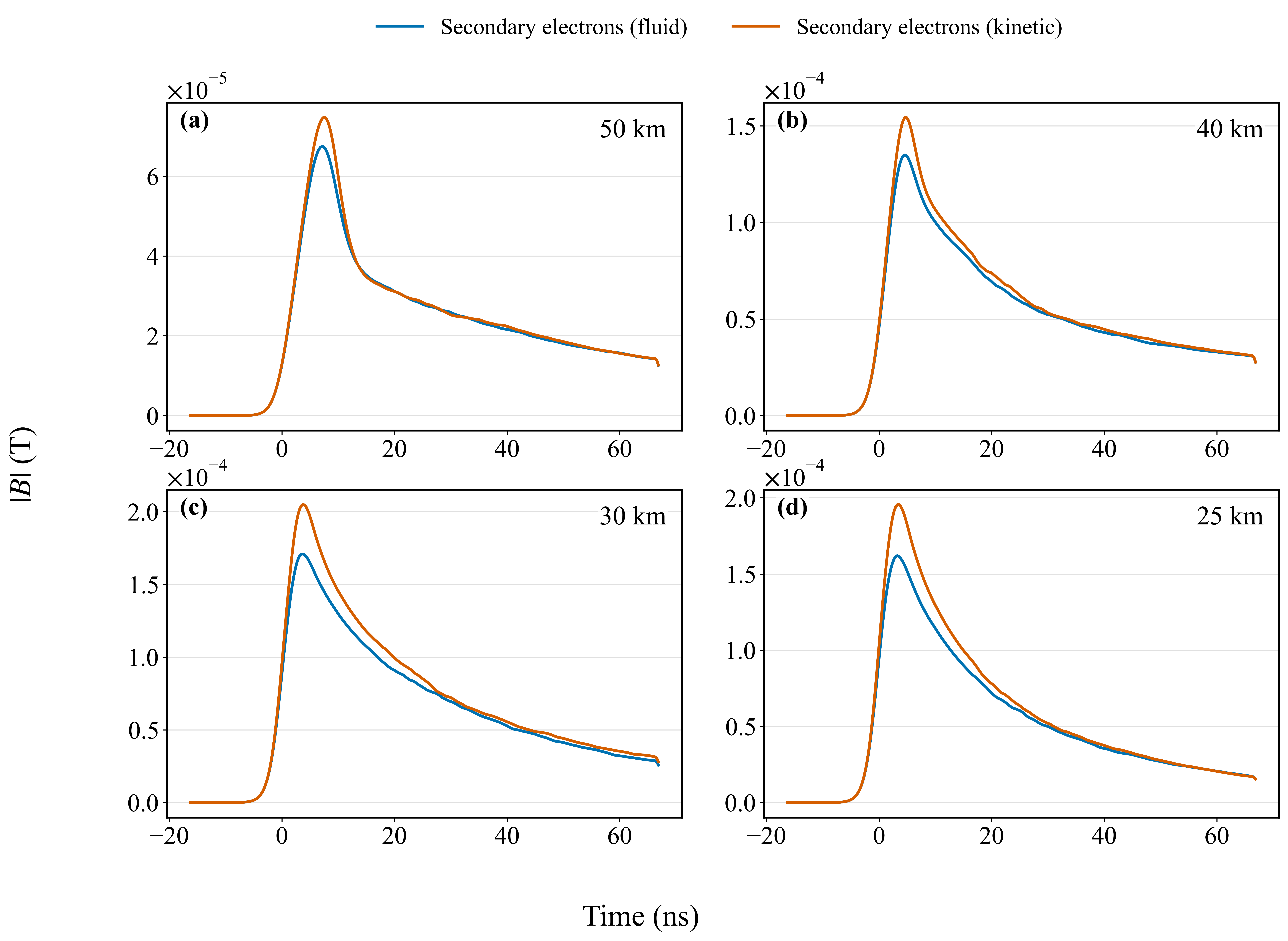}
\caption{Magnetic-field magnitude profiles at the same four altitudes; the line colors have the same meanings as in Figure~\ref{fig:efield_profiles}.}
\label{fig:bfield_profiles}
\end{figure}

Figures~\ref{fig:efield_profiles} and \ref{fig:bfield_profiles} show the electric- and magnetic-field time profiles at 50, 40, 30, and \SI{25}{km}. As the pulse propagates 
downward, the electric-field peak first increases, reaches a plateau near 30 km, and decreases slightly by 25 km. The kinetic-model peaks for both fields are higher overall; 
for example, the electric-field peak at 40 km rises from \SI{40.48}{kV.m^{-1}} to \SI{46.28}{kV.m^{-1}}. Table~\ref{tab:field_peaks} lists the peak values at each altitude.

Table~\ref{tab:field_peaks} lists the largest local field magnitudes in each profile. The electric-field peak rises by 10.7\% at \SI{50}{km}, 14.3\% at \SI{40}{km}, 19.9\% at \SI{30}{km}, 
and 20.8\% at \SI{25}{km}. The magnetic-field peak also rises, by 10.8--20.8\% across these profiles.

\begin{table}[htbp]
\centering
\caption{Local field peaks for the fluid model based on the equilibrium assumption and the kinetic model accounting for secondary-electron nonequilibrium.}
\label{tab:field_peaks}
\small
\begin{tabular}{rrrrrrr}
\toprule
Altitude & \multicolumn{3}{c}{Peak \(|\mathbf{E}_\perp|\) (\si{kV.m^{-1}})} & \multicolumn{3}{c}{Peak \(|\mathbf{B}_\perp|\) (\si{\micro T})} \\
\cmidrule(lr){2-4}\cmidrule(lr){5-7}
(\si{km}) & Equilibrium & Kinetic & Change & Equilibrium & Kinetic & Change \\
\midrule
50 & 20.22 & 22.39 & \(+10.7\%\) & 67.40 & 74.68 & \(+10.8\%\) \\
40 & 40.48 & 46.28 & \(+14.3\%\) & 134.80 & 154.35 & \(+14.5\%\) \\
30 & 51.24 & 61.45 & \(+19.9\%\) & 170.90 & 204.79 & \(+19.8\%\) \\
25 & 48.57 & 58.65 & \(+20.8\%\) & 161.84 & 195.52 & \(+20.8\%\) \\
\bottomrule
\end{tabular}
\end{table}

\begin{figure}[p]
\centering
\includegraphics[width=0.98\linewidth,height=0.72\textheight,keepaspectratio]{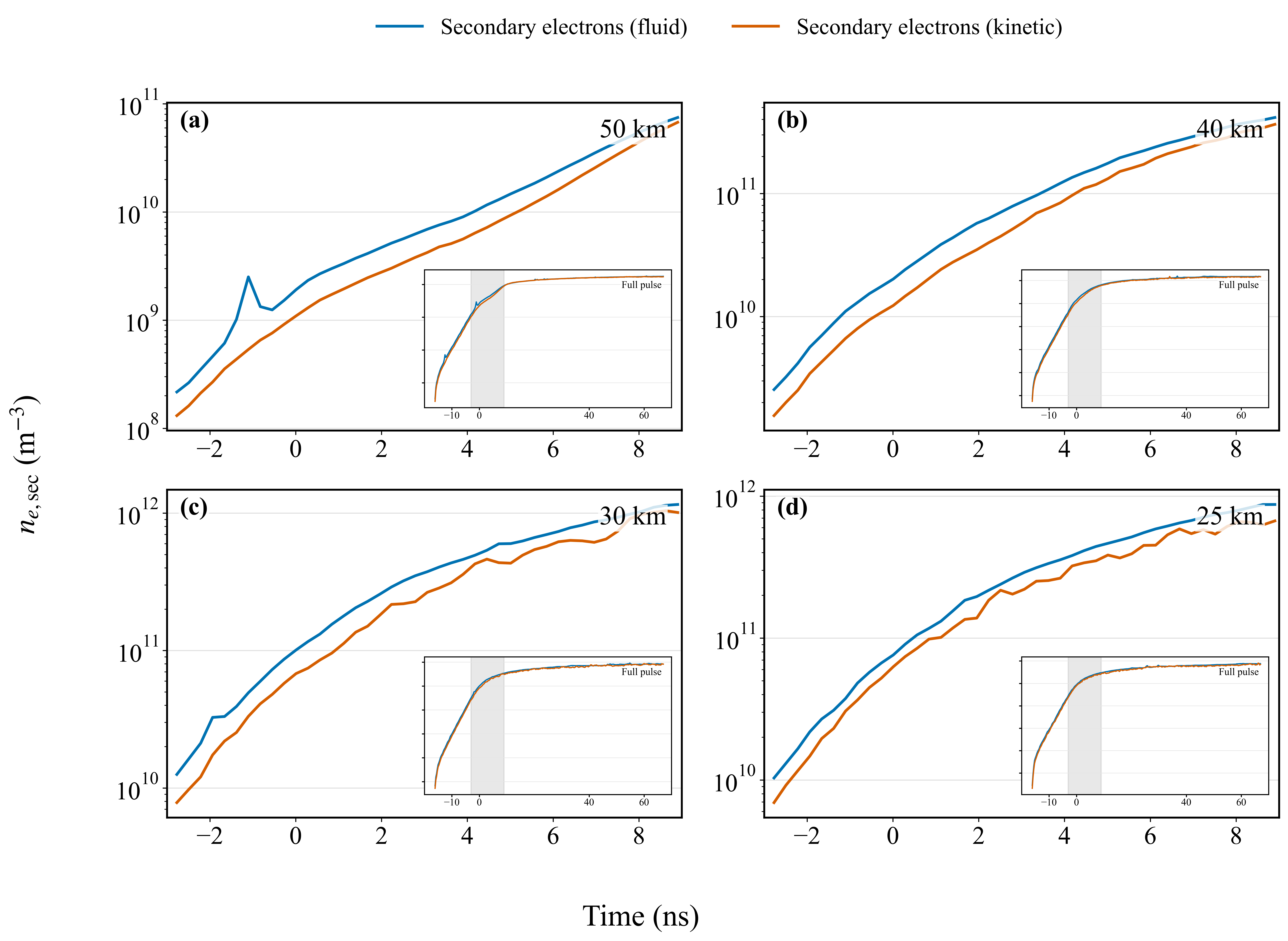}
\caption{Total secondary-electron number density, \(n_{e,\mathrm{sec}}=n_{e,\mathrm{Ohm/S1}}+n_{e,\mathrm{PIC}}\), at 50, 40, 30, and \SI{25}{km}. Blue denotes 
the equilibrium-assumption fluid model; orange denotes the kinetic model accounting for secondary-electron nonequilibrium. The lower-right inset in each panel 
shows the density over the full simulated interval at that altitude; the gray band marks the interval enlarged in the main panel.}
\label{fig:density}
\end{figure}

Figure~\ref{fig:density} shows how secondary-electron nonequilibrium affects the secondary-electron number density. When secondary-electron relaxation is included, 
the density lags behind the value predicted by the fluid model based on the equilibrium assumption. The maximum relative deviations at 50, 40, 30, and \SI{25}{km} are 
43\%, 39\%, 33\%, and 18\%, respectively. As the pulse propagates downward into denser air, electron-collision relaxation becomes faster and the local lag weakens.

\begin{figure}[p]
\centering
\includegraphics[width=0.98\linewidth,height=0.72\textheight,keepaspectratio]{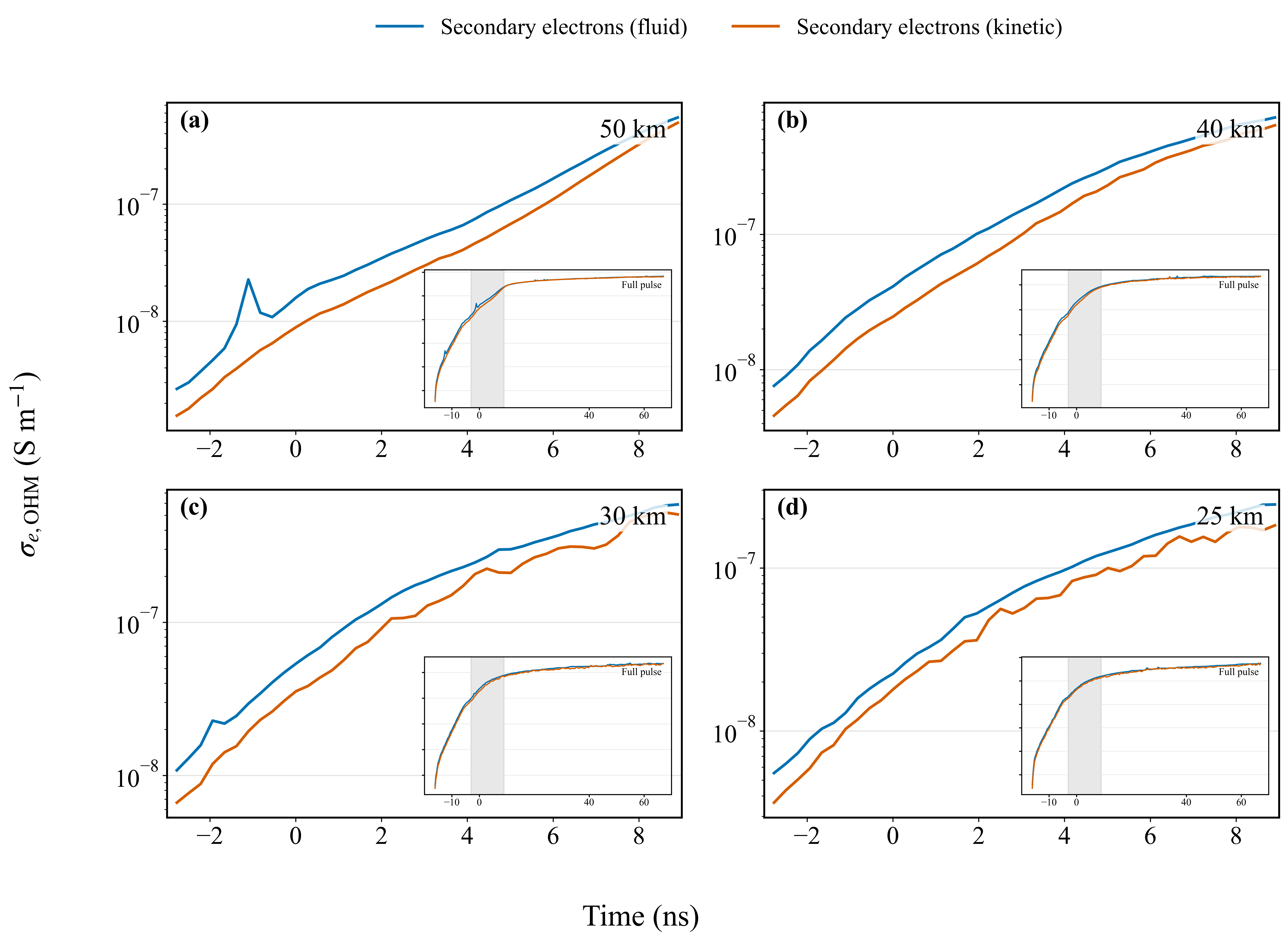}
\caption{Fluid-component secondary-electron conductivity, \(\sigma_{e,\mathrm{Ohm}}\), at the four diagnostic altitudes. The lower-right inset in each panel shows 
the conductivity over the full simulated interval at that altitude; the gray band marks the interval enlarged in the main panel.}
\label{fig:ohm_sigma}
\end{figure}

\begin{figure}[p]
\centering
\includegraphics[width=0.98\linewidth,height=0.72\textheight,keepaspectratio]{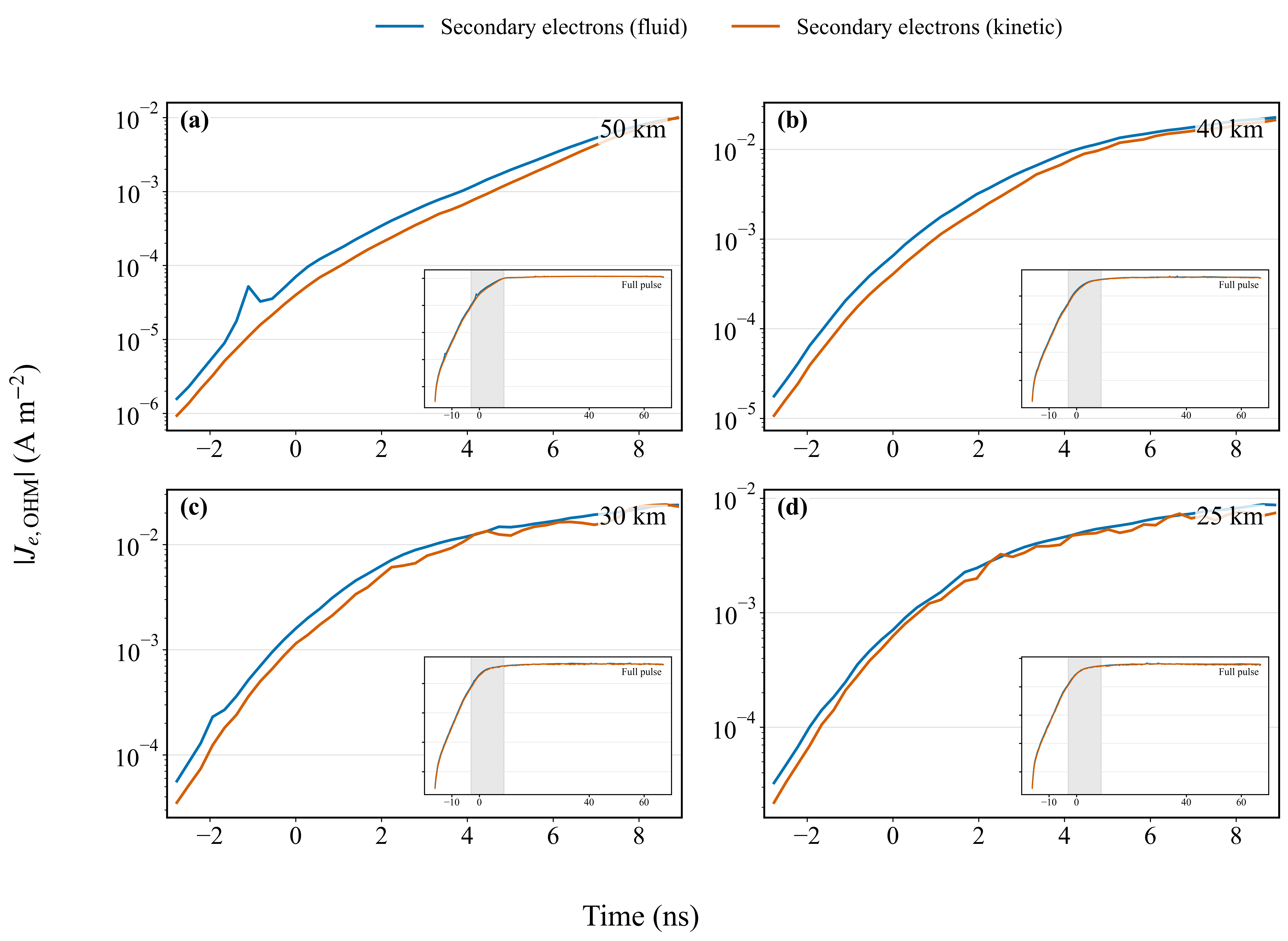}
\caption{Magnitude of the fluid-component secondary current, \(|\mathbf{J}_{e,\mathrm{Ohm}}|\), at the four diagnostic altitudes. The lower-right inset in each 
panel shows the current over the full simulated interval at that altitude; the gray band marks the interval enlarged in the main panel.}
\label{fig:ohm_current}
\end{figure}

Figures~\ref{fig:ohm_sigma} and \ref{fig:ohm_current} show the fluid-component conductivity and secondary-current magnitude. When secondary-electron relaxation is 
included, the fluid conductivity decreases by about 44\%, 40\%, 34\%, and 20\% at 50, 40, 30, and \SI{25}{km}, respectively; the fluid secondary-current magnitude 
decreases by about 43\%, 38\%, 28\%, and 12\%.

We also simulated a 1-MeV gamma-ray case using the parameters reported by Gilbert et al. (2013): a 1-kt gamma-energy normalization; a QEXP source 
with $\alpha=10^{10}\ {\rm s^{-1}}$ and $\beta=10^8\ {\rm s^{-1}}$; a $0.56$-G geomagnetic field with a $65^\circ$ dip; a burst height of $\SI{75}{km}$; 
and a southward observation at a zenith angle of $60^\circ$. The corresponding ground range is $\SI{126.235}{km}$. In this reproduction, the peak is 
about $\SI{22.2}{kV.m^{-1}}$ for the fluid model based on the equilibrium assumption and about $\SI{26.8}{kV.m^{-1}}$ for the kinetic model that accounts 
for secondary-electron nonequilibrium, an increase of $20.7\%$.

\begin{figure}[!htbp]
\centering
\includegraphics[width=0.98\linewidth]{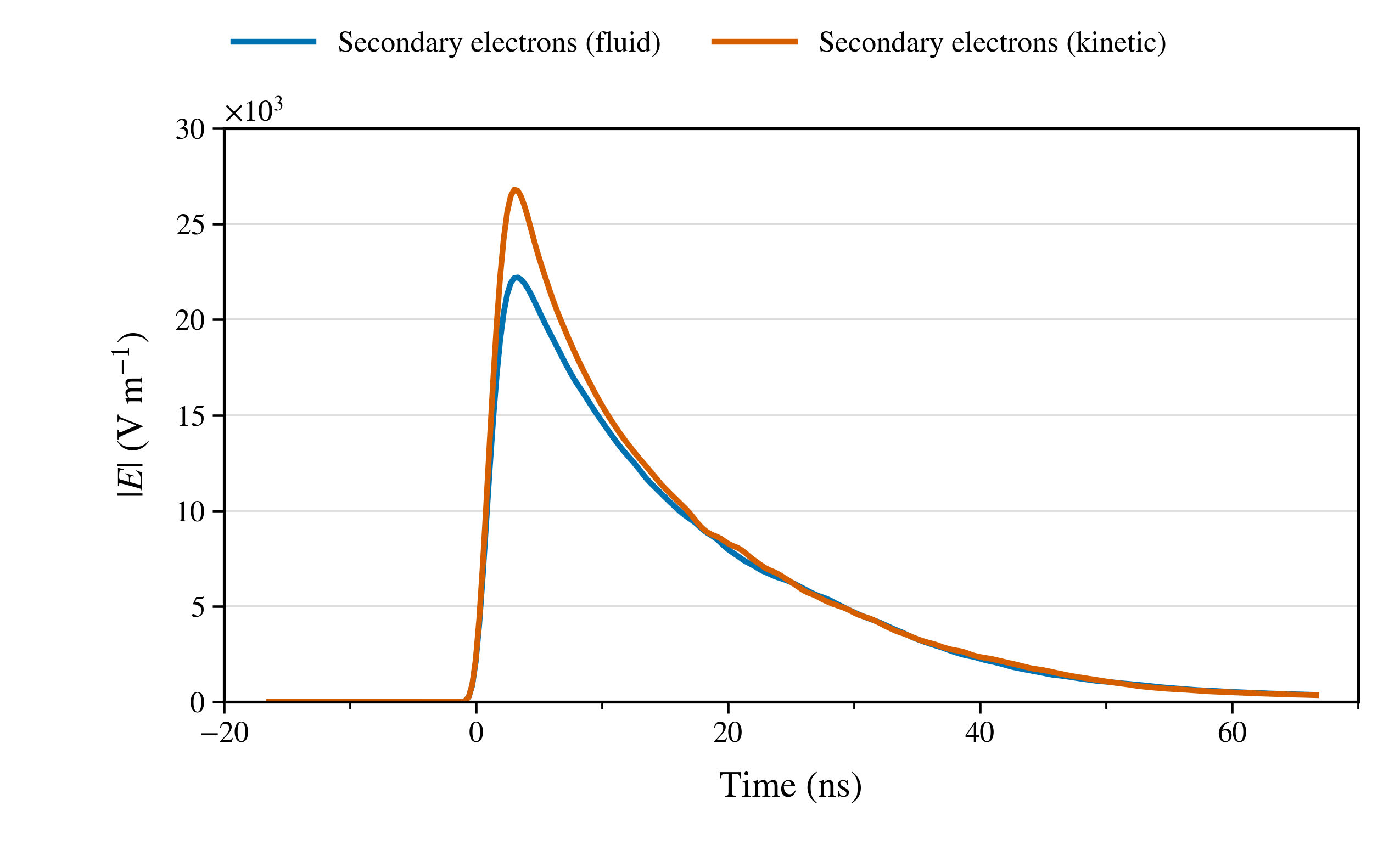}
\caption{Ground electric-field waveforms for the \SI{1}{MeV} gamma-ray case using the parameters of Gilbert et al. (2013). Blue denotes the equilibrium-assumption 
fluid model; orange denotes the kinetic model accounting for secondary-electron nonequilibrium. The peaks are approximately \SI{22.2}{kV.m^{-1}} and \SI{26.8}{kV.m^{-1}}.}
\label{fig:gilbert_reproduction}
\end{figure}

\clearpage
\section{Discussion}

This study adds a kinetic secondary-electron model to the EMPPIC framework \cite{Yao2024EMPPIC}. Because secondary-electron density is about three orders of 
magnitude greater than Compton-electron density, tracking the full secondary population with PIC would be computationally expensive. We therefore track only 
electrons above \SI{100}{eV}, about 2\% of the population, with PIC and represent the remaining low-energy electrons with a fluid model.

The baseline waveform agrees with the Leuthäuser (1992) reference results. We then examined the effect of secondary-electron nonequilibrium on the high-altitude 
EMP generated by \SI{2}{MeV} gamma rays. For the case with gamma-ray energy normalized to \SI{10}{kt}, the ground electric-field peak rises from \SI{39.83}{kV.m^{-1}} to 
\SI{49.83}{kV.m^{-1}}, an increase of 25.1\%. The secondary-electron density, conductivity, and current all show a lag associated with nonequilibrium relaxation, 
consistent with previous experimental and simulation results \cite{Soldatov2004GammaKinetics,Gilbert2013Nonequilibrium}. As the pulse propagates toward the ground, 
increasing atmospheric density shortens the relaxation time and weakens the local lags in density, conductivity, and current; meanwhile, the pulse-amplitude increase 
grows as the electromagnetic response accumulates along the propagation path. The Gilbert (2013) parameter case also shows a smaller nonequilibrium-induced increase 
for a \SI{1}{MeV} gamma-ray pulse than for the \SI{2}{MeV} case. The \SI{2}{MeV} gamma rays produce Compton electrons with energies of about \SI{1}{MeV}, compared 
with about \SI{0.5}{MeV} for \SI{1}{MeV} gamma rays. In the \SI{2}{MeV} case, ionization-produced secondary electrons have a lower mean energy and a larger angle 
relative to the incident Compton-electron direction. This shortens the nonequilibrium relaxation, weakens the conductivity lag, and reduces the effect on pulse amplitude.

The kinetic model quantifies how high-energy secondary-electron relaxation affects the high-altitude EMP peak. The results indicate that the protection threshold 
should account for the increase in peak field when this relaxation process is included.

\clearpage
\acknowledgments
DeepSeek was used to assist with translating author-provided Chinese text into English, editing the English text for grammar and clarity, preparing 
the manuscript in LaTeX, and conducting preliminary searches for literature relevant to the manuscript. It was not used to generate or analyze simulation data 
or to produce figures. The authors reviewed the AI-assisted text and any suggested sources and take full responsibility for the final manuscript.
This work was supported by the National Natural Science Foundation of China under Grant Nos. 12571461 and 12471340.

\section*{Availability Statement}
All numerical data underlying the figures, along with the scripts used to process and plot them, will be deposited in the public Zenodo repository (DOI: 10.5281/zenodo.24736364). The EMPPIC source code used in this study is subject to national confidentiality restrictions and therefore cannot be released publicly. 
\bibliography{references}

\end{document}